\documentclass[conference]{IEEEtran}
\IEEEoverridecommandlockouts
\usepackage{cite}
\usepackage{amsmath,amssymb,amsfonts}
\usepackage{algorithmic}
\usepackage{graphicx}
\usepackage{textcomp}
\usepackage{xcolor}
\def\BibTeX{{\rm B\kern-.05em{\sc i\kern-.025em b}\kern-.08em
    T\kern-.1667em\lower.7ex\hbox{E}\kern-.125emX}}

\usepackage{hyperref}
\usepackage{enumitem}
\usepackage{booktabs}
\usepackage{siunitx}
\usepackage{pgfplots}
\usepackage{xfrac}
\pgfplotsset{compat=1.18}
\usepgfplotslibrary{fillbetween,groupplots}
\usepackage{subcaption}
\usepackage{balance}
\usepackage{soul}
\usepackage{pifont}
\usepackage{amsthm}
\usepackage{mathtools}

\usepackage{tikz}
\usetikzlibrary{arrows.meta}

\usetikzlibrary{shapes.geometric}

\newtheorem{theorem}{Theorem}

\newcommand*{\boldtau}{\boldsymbol{\tau}}
\newcommand*{\boldtheta}{\boldsymbol{\theta}}
\newcommand*{\boldsigma}{\boldsymbol{\Sigma}}

\DeclareSIUnit\bpcu{bpcu}

\definecolor{plot0}{HTML}{004488}
\definecolor{plot1}{HTML}{DDAA33}
\definecolor{plot2}{HTML}{BB5566}
\definecolor{plot3}{HTML}{000000}
\definecolor{plot4}{HTML}{AAAAAA}

\begin{document}
\bstctlcite{IEEEexample:BSTcontrol}

\title{Learned Codes for Secure Integrated Sensing and Communications Systems\\
\thanks{This work was supported in part by the German Research Foundation (DFG) as part of Germany’s Excellence Strategy - EXC 2050/2 - Project ID 390696704 - Cluster of Excellence ``Centre for Tactile Internet with Human-in-the-Loop'' (CeTI) of Technische Universität Dresden, by the German Federal Ministry of Research, Technology and Space (BMFTR) within the national initiative on 6G Communication Systems through the transfer hubs 6G-life under Grant 16KIS2413K and 6GEM+ under Grants 16KIS2412 and 16KISS005 and the Swedish Foundation for Strategic Research (SSF). This publication is based upon work from COST Action 6G-PHYSEC (CA22168), supported by COST (European Cooperation in Science and Technology).\\
Disclosure: The authors used OpenAI's Codex (GPT-6 Astra) during the preparation of this work. The agent assisted in the exploration of the idea and the generation of code for the numerical evaluations. Moreover, it was used for checking the mathematical derivations, generating the figures and proofreading the manuscript. Every statement and proof was independently verified by the authors, who assume full responsibility for the contents.}}

\author{\IEEEauthorblockN{Daniel Seifert\textsuperscript{$*$}, Rafael F. Schaefer\textsuperscript{$*$}, and Onur Günlü\textsuperscript{$\dagger$$\ddagger$}}
\IEEEauthorblockA{\textsuperscript{$*$}Chair of Information Theory and Machine Learning, Technische Universität Dresden, Germany \\
\textsuperscript{$\dagger$}Lehrstuhl für Nachrichtentechnik, Technische Universität Dortmund, Germany \\
\textsuperscript{$\ddagger$}Information Theory and Security Laboratory (ITSL), Linköping University, Sweden\\
\{daniel.seifert, rafael.schaefer\}@tu-dresden.de, onur.guenlue@tu-dortmund.de}
}

\maketitle

\begin{abstract}
Integrated sensing and communications (ISAC) systems use shared waveforms for communication and sensing, creating a confidentiality challenge as a sensing target can overhear the transmitted message. We propose a learned short-blocklength wiretap code design that jointly addresses communication reliability, information leakage, and monostatic range sensing of both the legitimate receiver and an eavesdropper via a weighted loss function. We consider Rayleigh block fading and a calibrated deterministic propagation model, where for the latter we derive Cramér-Rao bounds (CRB) for two-target delay estimation and characterize their dependence on the target range and the transmitted codeword. Numerical evaluations characterize the learned encoder designs through block error rate, information leakage, and delay-estimation bounds. The evaluated scenarios are dominated by the reliability-secrecy trade-off, while even modest weighting of the sensing loss can significantly reduce the delay estimation bounds.
\end{abstract}

% ...
\vspace{-0.2cm}
\section{Introduction}
Integrated sensing and communications (ISAC) promises to make communications systems more aware of their surroundings and, thus, enable rapid adaptation to changing environmental conditions. In order to integrate this additional functionality efficiently, ISAC aims to perform both tasks on shared resources in terms of hardware, waveforms and spectrum.  While communication-centric and sensing-centric designs aim to support the complementary functionality by means of their prevalent physical layer waveforms, joint designs try to find dual-functional signals that can exploit the trade-off more effectively~\cite{liuSensingCommunicationSignals2025a}. In this context, particular attention is paid to the impact of modulation, constellation and pulse shaping design on the communication-sensing trade-off. From an information-theoretic perspective, this trade-off can be described as a rate-distortion problem, as proposed in~\cite{liuDeterministicRandomTradeoffIntegrated2023}.

Sharing a waveform also introduces a confidentiality challenge: a target illuminated for sensing may receive information intended for the legitimate receiver. Thus, several efforts have been made in recent years to incorporate the notions of physical layer security (PLS) into ISAC. In~\cite{wellingSecureIntegratedSensing2026a}, an information-theoretic overview of integrating security into ISAC systems is provided, advocating for a joint treatment of reliability, sensing and security requirements. In this respect,~\cite{gunluSecureIntegratedSensing2023} characterized the secrecy-distortion region in an ISAC model with partial and full secrecy for degraded channels and~\cite{wellingLowlatencySecureIntegrated2024} extended these results for finite blocklengths for a model with transmitter actions. The comprehensive survey in~\cite{matsuminePhysicalLayerSecurity2025a} focuses on more practical physical layer techniques for ISAC systems, namely by applying beamforming and artificial noise as in~\cite{suSensingAssistedEavesdropperEstimation2024}. Moreover, it identifies the design of practical coding and modulation schemes that integrate PLS into ISAC as a future research direction.

In terms of practical code constructions, deep learning-based approaches have been applied to strike a balance between the communications and sensing objectives: The authors of~\cite{kimShortLengthCodeDesigns2024} propose an end-to-end learned coded-modulation design that implements a weighted loss function to navigate this trade-off. This approach is in~\cite{kimShortLengthCodeDesigns2026} extended to include more realistic channel models, longer blocklengths and more rigorous bounds for multi-target delay estimation. Focusing on the reliability-secrecy trade-off, modular designs combining learned reliability codes with hash-function-based secrecy layers have been studied in~\cite{ranaShortBlocklengthWiretap2023, seifertModularNeuralWiretap2025}.

Motivated by these recent developments, this work proposes learned short-length code designs that are jointly optimized for the objectives of reliable communication, sensing and secrecy. Specifically, we consider a weighted three-objective loss function for a system that performs maximum-likelihood decoding at the legitimate receiver and monostatic range sensing at the transmitter under Rayleigh block fading and a calibrated deterministic propagation model. To this end, we derive the Cramér-Rao bound (CRB) for the delay estimation under deterministic fading and illustrate range-dependent regions of carrier-phase-dependent coupling between the two delay parameters, which cannot be observed in the modified CRB (MCRB) for Rayleigh fading. We evaluate the constellations learned by the encoder and characterize the performance of the designed codes in terms of the achieved block error rate (BLER), leakage, and delay estimation bounds for different loss-weight configurations. We demonstrate the dominant reliability–leakage trade-off in the evaluated scenarios and show that assigning even a modest weight to the sensing objective substantially reduces the delay-estimation bounds relative to reliability-only pre-training.

\section{System Model}

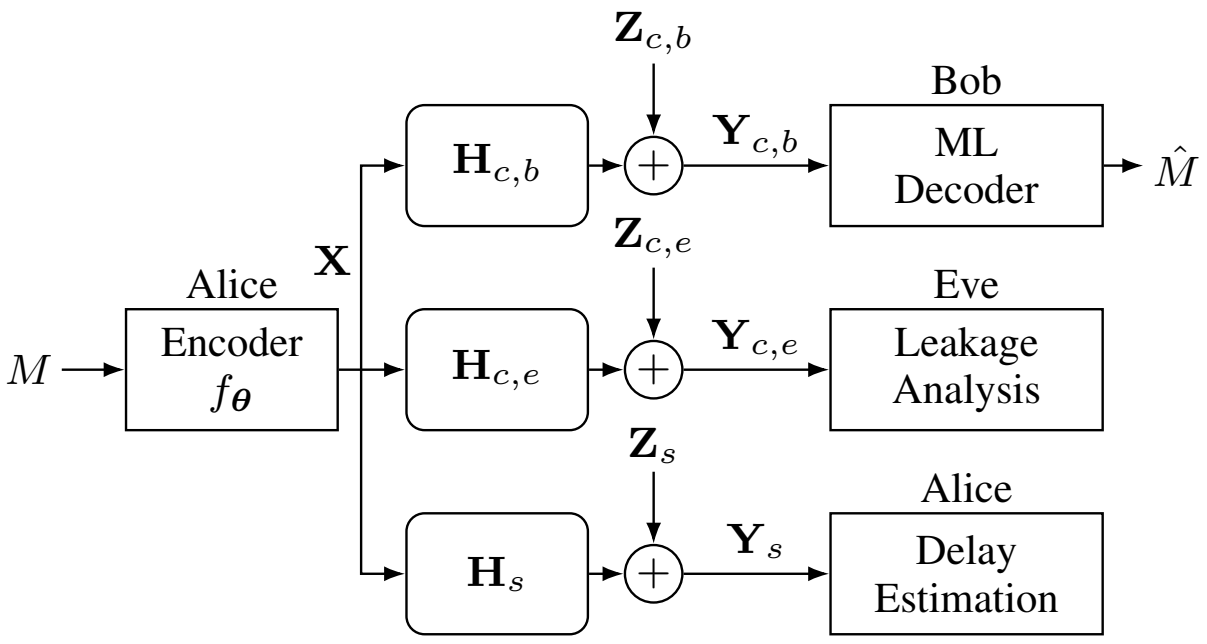
\begin{figure}[t]
  \centering
  \begin{tikzpicture}[
    scale=0.9,
    x=1cm, y=1cm,
    font=\footnotesize,
    line width=0.45pt,
    >={Latex[length=1.4mm,width=1.0mm]},
    block/.style={
      draw, rectangle, align=center,
      minimum height=8mm, inner sep=2.5pt
    },
    channel/.style={
      block, rounded corners=1.2mm, minimum width=12mm
    },
    sum/.style={
      draw, circle, minimum size=3.8mm, inner sep=0pt
    },
    signal/.style={inner sep=1.5pt},
    receiver/.style={block, minimum width=18mm},
    analysis/.style={receiver}
  ]
    \coordinate (input) at (0,0);
    \node[block,minimum width=14mm] (tx) at (1.25,0)
      {Encoder\\$f_{\boldtheta}$};
    \node[signal,above] at (tx.north) {Alice};
    \coordinate (split) at (2.20,0);

    \node[channel] (hb) at (3.20,1.50) {$\mathbf H_{c,b}$};
    \node[channel] (he) at (3.20,0)    {$\mathbf H_{c,e}$};
    \node[channel] (hs) at (3.20,-1.50) {$\mathbf H_s$};
    \node[sum] (nb) at (4.35,1.50) {$+$};
    \node[sum] (ne) at (4.35,0)    {$+$};
    \node[sum] (ns) at (4.35,-1.50) {$+$};

    \node[signal,left] at (input) {$M$};
    \draw[->] (input) -- (tx.west);
    \draw (tx.east) -- (split);
    \node[signal,left] at (2.20,0.80) {$\mathbf{X}$};
    \draw[->] (split) |- (hb.west);
    \draw[->] (split) -- (he.west);
    \draw[->] (split) |- (hs.west);

    \draw[->] (hb.east) -- (nb.west);
    \draw[->] (he.east) -- (ne.west);
    \draw[->] (hs.east) -- (ns.west);
    \draw[->] (4.35,2.25) node[signal,above] {$\mathbf Z_{c,b}$}
      -- (nb.north);
    \draw[->] (4.35,0.75) node[signal,above] {$\mathbf Z_{c,e}$}
      -- (ne.north);
    \draw[->] (4.35,-0.75) node[signal,above] {$\mathbf Z_s$}
      -- (ns.north);

    \node[receiver] (bob) at (6.65,1.50)
      {ML\\Decoder};
    \node[signal,above] at (bob.north) {Bob};
    \draw[->] (nb.east) --
      node[signal,above,text height=1.5ex,text depth=0.5ex] {$\mathbf{Y}_{c,b}$} (bob.west);
    \draw[->] (bob.east) -- (7.95,1.50)
      node[signal,right] {$\hat{M}$};

    \node[analysis] (leakage) at (6.65,0) {Leakage\\Analysis};
    \node[signal,above] at (leakage.north) {Eve};
    \draw[->] (ne.east) --
      node[signal,above,text height=1.5ex,text depth=0.5ex] {$\mathbf{Y}_{c,e}$} (leakage.west);

    \node[receiver] (sensing) at (6.65,-1.50) {Delay\\Estimation};
    \node[signal,above] at (sensing.north) {Alice};
    \draw[->] (ns.east) --
      node[signal,above,text height=1.5ex,text depth=0.5ex] {$\mathbf{Y}_s$} (sensing.west);
  \end{tikzpicture}
  \caption{Secure ISAC system model.}
  \label{fig:isac-system}
  \vspace{-0.5cm}
\end{figure}

As shown in Fig.~\ref{fig:isac-system}, we consider a block fading wiretap channel where the sender Alice encodes a confidential message~$M\sim\mathrm{Unif(\mathcal{M})}$,~$\mathcal{M} =\{1,\dots,2^K\}$ into~$\mathbf{X} = f_{\boldtheta}(M)=\mathbf{x}_M\in\mathbb{C}^{N\times1}$ and transmits the pulse-shaped block to the legitimate receiver Bob who receives~$\mathbf{Y}_{c,b}\in\mathbb{C}^{N\times1}$. Moreover, the eavesdropper Eve observes~$\mathbf{Y}_{c,e}\in\mathbb{C}^{N\times1}$. Alice performs monostatic sensing and estimates the time delay, and thus the range, to the other two parties via the sensing signal~$\mathbf{Y}_{s}\in\mathbb{C}^{N\times1}$. Therefore, there are two communication paths~$\left(\mathcal{X}, p_{\mathbf{Y}_{c,b}\mid \mathbf{X}}, \mathcal{Y}_{c,b}\right)$, $\left(\mathcal{X},p_{\mathbf{Y}_{c,e}\mid \mathbf{X}}, \mathcal{Y}_{c,e}\right)$, and one sensing path~$\left(\mathcal{X}, p_{\mathbf{Y}_{s}\mid \mathbf{X}}, \mathcal{Y}_s\right)$. These paths are characterized by their respective channel matrices~$\mathbf{H}_{c,b}, \mathbf{H}_{c,e}, \mathbf{H}_s \in\mathbb{C}^{N\times N}$ that describe the combined effects of transmit pulse shaping, propagation, and receive matched filtering at the symbol level. The distances between Alice and Bob and Alice and Eve are assumed to remain fixed, resulting in static delays for the two communication paths~$\tau_{c,b}$ and~$\tau_{c,e}$. We further assume the round-trip sensing delays~$\tau_{s,b} = 2\tau_{c,b}$ and~$\tau_{s,e} = 2\tau_{c,e}$. Moreover, we set the carrier frequency~$f_c = \SI{1}{\giga\hertz}$ and the symbol duration~$T_s = {10^{-7}}\si{\second}$. All links are assumed to have mutually independent noise vectors with identical distributions~$\mathbf{Z}_{c,b}, \mathbf{Z}_{c,e}, \mathbf{Z}_{s}\sim\mathcal{CN}(0, N_0\mathbf{I}_N)$.

\subsection{Communication Channel}
Using~$i\in\{b,e\}$ to distinguish between the targets Bob and Eve, the communication links are defined as
\begin{align}
    \mathbf{Y}_{c,i} & = \mathbf{H}_{c,i}\mathbf{X} + \mathbf{Z}_{c,i} \\
    & = H_{c,i}\left({\tau_{c,i}}\right) \mathbf{P}\left(\tau_{c,i}\right)\mathbf{X} + \mathbf{Z}_{c,i} \\
    & = H_{c,i}\left({\tau_{c,i}}\right) \mathbf{V}\left(\tau_{c,i}\right) + \mathbf{Z}_{c,i} \label{eq:comm_model}
\end{align}
where~$\mathbf{P}(\tau)\in\mathbb{R}^{N \times N}$ is a Toeplitz matrix with~$\left[\mathbf{P}(\tau)\right]_{nk}\coloneq p\left((n-k)T_s - \tau \right)$ and~$p(t) = \mathrm{sinc}(t/T_s) = (\sin\pi t/T_s)/(\pi t/T_s)$ is the Nyquist pulse that is the result of the matched-filtering operation. With respect to the block fading coefficients~$H_{c,i}({\tau_{c,i}})$, we consider two cases:
\begin{itemize}
    \item Rayleigh fading:~$H_{c,i}({\tau_{c,i}}) = H_{c,i}\sim\mathcal{CN}(0,\beta_{c,i})$ and
    \item Deterministic fading, based on the free-space path loss for one-way communications links~\cite[Sec. 4.10-2]{proakis2013}:
    \begin{align}
        H_{c,i} = h_{c,i}({\tau_{c,i}}) = \exp\left({-j2\pi f_c \tau_{c,i}}\right)/\left(4\pi f_c \tau_{c,i}\right) \text{.}
    \end{align}
\end{itemize}

\subsection{Sensing Channel}
On the monostatic sensing channel, the received signal~$\mathbf{Y}_s$ is represented by a superposition of the signals individually reflected from the targets Bob and Eve, where~$\tau_{s,i}$ is the round-trip propagation delay:
\begin{align}
    \mathbf{Y}_{s} & = \mathbf{H}_{s}\mathbf{X} + \mathbf{Z}_s = \sum_{i\in\{\mathrm b,\mathrm e\}} H_{\mathrm s,i}\mathbf P(\tau_{\mathrm s,i}) \mathbf{X}  + \mathbf{Z}_s \text{.} \label{eq:sensing_channel}
\end{align}
Following~\cite{liuSensingCommunicationSignals2025a}, we neglect clutter to focus on the effects of the two target reflections on the delay estimation performance. For the block fading, we again distinguish between two cases:
\begin{itemize}
    \item Rayleigh fading:~$H_{s,i}({\tau_{s,i}}) = H_{s,i}\sim\mathcal{CN}(0,\beta_{s,i})$ and
    \item Deterministic fading, based on the monostatic radar equation under free-space propagation~\cite[Ch. 1.4]{skolnik2008}:
    \begin{align}
        \label{eq:fading_sensing}
        H_{s,i}({\tau_{s,i}}) = h_{s,i}({\tau_{s,i}}) = \frac{4\sqrt{\sigma} \exp\left({-j2\pi f_c \tau_{s,i}}\right)}{\left( 4\pi \right)^{3/2} c f_c\tau_{s,i}^2} \text{.}
    \end{align}
\end{itemize}
To focus on delay estimation, we assume ideal isotropic antennas, i.e., unit antenna gain. Moreover, the radar cross section (RCS) is fixed to~$\sigma=\SI{1}{\meter\squared}$ for all targets and calibration is assumed to eliminate target-dependent scattering phase offsets.

\subsection{Cramér-Rao Bounds on Delay Estimation}

The CRB lower-bounds the covariance of an unbiased estimator, providing a means to quantify its precision in a given estimation problem. Given a deterministic parameter vector~$\mathbf{u} \in \mathbb{R}^d$ to be estimated, the observation vector~$\mathbf{y}$ and the probability density~$p_{\mathbf{Y}}(\mathbf{y};\mathbf{u})$, it is defined as the inverse of the Fisher information matrix (FIM)~$\mathbf{J}$
\begin{align}
    \mathrm{Cov}\left( \hat{\mathbf{u}} \right) \succeq  \mathbf{J}(\mathbf{u})^{-1}\text{,}
\end{align}
where the~$(i,j)$-th element of the FIM is given by
\begin{align}
    \left[\mathbf{J}(\mathbf{u})\right]_{i,j} = -\mathbb{E}_{\mathbf{Y};\mathbf{u}} \left[ \frac{\partial^2\log\left( p_\mathbf{Y}(\mathbf{Y};\mathbf{u}) \right)}{\partial u_i \partial u_j} \right]\text{.}
\end{align}
Moreover, the estimation problem can involve nuisance parameters~$\boldsymbol{\Xi}\in\mathbb{R}^e$ that may influence the estimation and must be taken into account.~\cite{millerModifiedCramerRaoBound1978} uses the expectation over the CRB for each realization of~$\boldsymbol{\Xi}$ to deal with the nuisance parameter. Moreover, a modified CRB (MCRB) has been proposed by~\cite{giniModifiedCramerRaoBound1998} which performs the averaging of the FIM before the matrix inversion, simplifying its computation.

For the case of Rayleigh block fading,~\cite{kimShortLengthCodeDesigns2026} provides the MCRB for each delay~$\tau_a$ as
\begin{multline}
    \mathrm{Var}\left( \hat{\tau}_a| \mathbf{x}_{m} \right) \geq \mathrm{MCRB}_a \left(\mathbf{x}_m, \boldtau \right) \\
    = \frac{N_0}{2\beta_{s,a}} \left( \sum^N_{n=1}\left|\sum^N_{k=1} [\mathbf{x}_m]_k p'\left( (n-k)T_s-\tau_a \right) \right|^2 \right)^{-1} \text{,} \label{eq:mcrb}
\end{multline}
where~$p'(t) = dp(t)/dt$.

If we consider the two-target sensing scenario for deterministic fading, we can derive the exact CRB as follows. For brevity, we define~$\tau_1:=\tau_{s,b}$,$\tau_2:=\tau_{s,e}$.
\begin{theorem}[Two-target delay CRB]
\label{theorem:crb}
    Consider a two-target delay estimation problem with the delay vector~$\boldtau = (\tau_1, \tau_2)^\mathrm{T}$, deterministic fading coefficients defined in~(\ref{eq:fading_sensing}), a known transmitted codeword~$\mathbf{x}_m$ and noise covariance~$N_0\mathbf{I}_N$. Define the~$(i,j)$-th entry of the FIM~$\mathbf{J}$ and the normalized coupling coefficient~$\rho$ as
    \begin{align}
        J_{ij}\coloneqq \frac{2}{N_0}\operatorname{Re} \{\mathbf d_i^{\mathrm H}\mathbf d_j\}, \qquad \rho\coloneqq \frac{J_{12}}{\sqrt{J_{11}J_{22}}}\text{,} \label{eq:rho}
    \end{align}
    where~$ \mathbf d_i \coloneqq \frac{\partial}{\partial\tau_i} \left[h_{s,i}(\tau_i)\mathbf P(\tau_i)\mathbf{x}_m\right]$ and~$i\in\{1,2\}$. If~$\mathbf{J}$ is positive definite, every unbiased delay estimator satisfies
    \begin{align}
        \mathrm{Var}_{\boldtau}\left( \hat{\tau}_i| \mathbf{x}_m \right) \geq \mathrm{CRB}_i\left(\mathbf{x}_m, \boldtau \right) \coloneq \frac{1}{J_{ii}\left(1-\rho^2 \right)}\text{.}
    \end{align}
\end{theorem}
\begin{proof}
Consider deterministic propagation with~$P$ sensing targets and the delay vector~$\boldsymbol\tau=(\tau_1,\ldots,\tau_P)^{\mathrm T}$, the conditional random vector~$\mathbf{Y}_s | M = m$ follows a complex Gaussian distribution~$\mathcal{CN}\left(\boldsymbol\mu_m(\boldsymbol\tau) ,N_0\mathbf{I}_N\right)$ where~$\boldsymbol\mu_m(\boldsymbol\tau)\coloneqq \sum_{a=1}^{P} h_{\mathrm s}(\tau_a)\mathbf P(\tau_a)\mathbf x_m$. Since the covariance of this multivariate Gaussian is independent of the parameter vector~$\boldtau$, the~$(a,b)$-th entry of the FIM is given by~\cite{kayFundamentalsStasticalSignalProcessingEstimationTheory1993} as
\begin{align}
    \left[\mathbf{J}(\boldtau;\mathbf{x}_m)\right]_{ab} & = \frac{2}{N_0} \mathfrak{Re} \left\{ \mathbf{d}_a^{\mathrm{H}} \mathbf{d}_b \right\}\text{,} \quad \text{where} \\
    \mathbf{d}_a  = \frac{\partial \boldsymbol\mu_m(\boldsymbol\tau)}{\partial \tau_a} & = h_s(\tau_a) \left[\alpha(\tau_a)\mathbf P(\tau_a) + \mathbf{P}'(\tau_a) \right]\mathbf{x}_m,
\end{align}
where~$[\mathbf{P}'(\tau_a)]_{nk} =-p'((n-k)T_s-\tau_a)$ and~$\alpha(\tau_a) = -\left(2/ \tau_a\right) - j2\pi f_c$. Due to the conjugate symmetry of the Hermitian inner product~$\mathbf{d}_a^{\mathrm{H}}\mathbf{d}_b = \left( \mathbf{d}_b^{\mathrm{H}}\mathbf{d}_a \right)^*$ and the~$\mathfrak{Re}\{\cdot\}$ operator, the FIM is real-valued and symmetric such that~$\left[\mathbf{J}(\boldtau;\mathbf{x}_m)\right]_{ab} = \left[\mathbf{J}(\boldtau;\mathbf{x}_m)\right]_{ba}$.

For the two-target wiretap channel case with~$P=2$, we can obtain a closed-form solution via the Schur complement as
\begin{align}
    \mathrm{Var}_{\boldtau}\left( \hat{\tau}_i| \mathbf{x}_m \right) & \geq \mathrm{CRB}_i\left(\mathbf{x}_m, \boldtau \right) = \left[\mathbf{J}(\boldtau;\mathbf{x}_m)^{-1}\right]_{ii} \\ 
    = \frac{J_{jj}}{J_{ii}J_{jj}-J_{ij}^{2}} & = \frac{1}{J_{ii}\left(1-\rho^2 \right)},\qquad j\ne i\text{,}
\end{align}
where~$\rho\coloneqq J_{12}/\sqrt{J_{11}J_{22}}$.
\end{proof}

\subsection{Leakage Estimation}
The information leakage is a fundamental metric to quantify the secrecy of the wiretap scenario as it describes the amount of information about the message~$M$ which is conveyed via the eavesdropper's observation~$\mathbf{Y}_{c,e}$. It is defined as~$I(M;\mathbf{Y}_{c,e})$, which for uniformly distributed messages can be expressed as
\begin{multline}
    I(M;\mathbf{Y}_{c,e}) = \frac{1}{|\mathcal{M}|} \sum^{|\mathcal{M}|}_{m_i=1} \int_{\mathbb{C}^N} p(\mathbf{y}_{c,e}|m_i) \\
    \times \log \frac{p(\mathbf{y}_{c,e}|m_i)}{\frac{1}{|\mathcal{M}|}\sum_{m_j=1}^{|\mathcal{M}|}p(\mathbf{y}_{c,e}|m_j)} d\mathbf{y}_{c,e} \text{.}
\end{multline}
According to~(\ref{eq:comm_model}), the required likelihood function~$p(\mathbf{y}_{c,e}|m,h_{c,e})$ is a complex Gaussian density
\begin{align}
    p(\mathbf{y}_{c,e}| m, h_{c,e}) = \frac{1}{(\pi N_0)^N} \exp\!\left( -\frac{\|\mathbf{y}_{c,e}- h_{c,e} \mathbf{v}_m\|^2}{N_0} \right)\text{,}
\end{align}
where we let~$\mathbf v_m(\tau_{c,e}):=\mathbf P(\tau_{c,e})\mathbf x_m = \mathbf{v}_m$ for brevity. Under Rayleigh block fading, Eve does not know the fading realization, so we marginalize over the fading coefficient to obtain
\begin{align}
    p(\mathbf{y}_{c,e}| m) = \int_{\mathbb{C}} p(\mathbf{y}_{c,e}\mid m, h_{c,e}) p_{H_{c,e}}(h_{c,e}) dh_{c,e} \text{.}
\end{align}
This marginalization again yields a Gaussian distribution as it reduces to a linear transformation of a Gaussian fading coefficient plus independent Gaussian noise:
\begin{align}
    p(\mathbf y_{c,e}| m) & = \frac{1}{\pi^N \det\Sigma_m} \exp\left( - \mathbf{y}_{c,e}^H \Sigma_m^{-1}\mathbf{y}_{c,e} \right)\text{,} \label{eq:likelihood_rayleigh_1}  \\
     \text{where} &\quad \Sigma_m = N_0 \mathbf{I}_N + \beta_{c,e}\mathbf{v}_m \mathbf{v}_m^H \text{.} \label{eq:likelihood_rayleigh_2}
\end{align}
The derivation of~(\ref{eq:likelihood_rayleigh_1})-(\ref{eq:likelihood_rayleigh_2}) is provided in the Appendix.

In the case of deterministic fading, there is no randomness in the fading coefficient, thus,
\begin{align}
    p(\mathbf{y}_{c,e}| m) = \frac{1}{(\pi N_0)^N} \exp\!\left( -\frac{\|\mathbf{y}_{c,e} - h_{c,e}\left({\tau_{c,e}}\right) \mathbf{v}_m\|^2}{N_0} \right) \text{.}
\end{align}

\section{Delay Bound Analysis}

Using a QPSK reference constellation, we examine the properties of the derived delay bounds for both Rayleigh and deterministic block fading in order to interpret the impact of these bounds on the optimization process. In order to make a fair comparison, for the rest of this work, for each communication link and sensing reflection we match the average Rayleigh channel power to the deterministic channel power such that~$\beta_{\mathrm c,i}=|h_{\mathrm c}(\tau_{\mathrm c,i})|^2$ and~$\beta_{\mathrm s,i}=|h_{\mathrm s,i}(\tau_{\mathrm s,i})|^2$. Moreover, we keep Bob's range fixed at~$d_b =\SI{0.5}{\meter}$, while Eve's range~$d_e$ is swept from~$\SI{0.3}{\meter}$ to~$\SI{1.2}{\meter}$.

Fig.~\ref{fig:bounds_vs_range} displays the delay bounds for the two parties. While the MCRB for Rayleigh fading is either constant for the static target Bob or increasing with Eve's distance, the CRB for deterministic fading exhibits distance-dependent non-monotonic ripple effects. These peaks occur approximately when the range separation~$|d_e-d_b|$ is an integer multiple of~$\lambda/4 = \SI{0.075}{\meter}$. They arise from the coupling via the non-diagonal FIM entries. More specifically, the coefficient~$\rho$ in~(\ref{eq:rho}) approaches~$\pm1$, increasing the joint CRB through the factor~$1/(1-\rho^2)$. Moreover, as the coupling between the delay parameters decreases, the CRB approaches a lower baseline~$1/J_{ii}$. Thus, the deterministic CRB exhibits a coupling penalty when the delay-sensitivity vectors become nearly aligned. This coupling does not appear in the Rayleigh-fading MCRB in~(\ref{eq:mcrb}), whose averaged conditional FIM is diagonal.

Moreover, Fig.~\ref{fig:bounds_vs_range_const_order} shows the bounds for QPSK sequences with different symbol orderings. For the block of~$N=16$ QPSK symbols, we consider cyclic repetition of symbols, repetition of groups of length~$4$ containing the same symbol, and random symbol ordering. Under Rayleigh block fading, Bob's delay bound does not depend on Eve's range, and the bound for grouped symbols lies significantly above the ones for cyclic and random ordering. For the deterministic fading case, in the ranges close to the regions of phase alignment, the influence of the symbol ordering becomes more apparent, whereas away from these regions, the bounds are similar across symbol orderings. At~$d_e=\SI{0.95}{\meter}$ the bounds differ by more than an order of magnitude. Also, the peaks for grouped and random ordering shift toward larger ranges because of cross-term overlaps of the delayed waveforms in the FIM.

As the delay-estimation CRBs are highly sensitive to the chosen static geometry, we are motivated to choose a strongly coupled sensing scenario for the rest of this work in order to illustrate the potential gains of a learned system in this domain. Namely, we will consider a geometry where Bob and Eve are located at~$\SI{0.5}{\meter}$ and~$\SI{0.95}{\meter}$ from the transmitter, respectively.

\begin{figure}
    \centering
    \definecolor{plot0}{HTML}{004488}
\definecolor{plot1}{HTML}{DDAA33}
\definecolor{plot2}{HTML}{BB5566}
\definecolor{plot3}{HTML}{000000}
\definecolor{plot4}{HTML}{AAAAAA}

\providecommand{\sensingPlotFontScale}{0.8}
\begingroup
\normalsize
\makeatletter
\pgfmathsetmacro{\sensingPlotFontSize}{\sensingPlotFontScale*\f@size}
\makeatother
\fontsize{\sensingPlotFontSize pt}{\sensingPlotFontScale\baselineskip}\selectfont
\begin{tikzpicture}
\foreach \target/\panel/\shift in {bob/Bob/0,eve/Eve/0.5} {
    \begin{semilogyaxis}[
        at={(\shift\linewidth,0)}, anchor=south west,
        width=0.5\linewidth, height=0.4\linewidth,
        title={\panel},
        title style={align=center, text width=0.47\linewidth, yshift=-0.2cm},
        xlabel={$d_e$ in m}, ylabel={MCRB/CRB in ns$^2$},
        xmin=0.26, xmax=1.24, xtick={0.4,0.8,1.2},
        grid=both, grid style={dashed,gray!30},
        extra x ticks={0.3492631579,0.4245789474,0.5752105263,0.6500526316,
            0.7253684211,0.8002105263,0.8750526316,0.9498947368,
            1.0247368421,1.0995789474,1.1748947368},
        extra x tick labels={},
        extra x tick style={grid=major, grid style={gray, densely dotted},
            tick style={draw=none}},
        legend to name=qpskRangeLegend-\target,
        legend columns=4,
        legend image post style={xscale=0.4},
        legend style={draw=black, nodes={scale=0.7}, /tikz/column sep=0.5em},
        unbounded coords=jump,
    ]
        \addplot[plot0, thick, no marks]
            table[x=eve_m,y=mcrb_ns2,col sep=comma]
            {data/sensing_distance_qpsk/fine_distance_sweep_\target.csv};
        \addlegendentry{Rayleigh MCRB}
        \addplot[plot1, thick, no marks]
            table[x=eve_m,y=crb_ns2,col sep=comma]
            {data/sensing_distance_qpsk/fine_distance_sweep_\target.csv};
        \addlegendentry{Determ., joint CRB}
        \addplot[plot2, thick, dashed, no marks]
            table[x=eve_m,y=uncoupled_crb_ns2,col sep=comma]
            {data/sensing_distance_qpsk/fine_distance_sweep_\target.csv};
        \addlegendentry{Determ.,~$1/J_{ii}$}
        \draw[plot3, densely dotted, thick]
            (rel axis cs:{(0.5-0.26)/(1.24-0.26)},0) --
            (rel axis cs:{(0.5-0.26)/(1.24-0.26)},1);
        \addlegendimage{plot3, densely dotted, thick}
        \addlegendentry{Equal Ranges}
    \end{semilogyaxis}
}
\node[anchor=north] at ([yshift=-0.1cm]current bounding box.south)
    {\pgfplotslegendfromname{qpskRangeLegend-bob}};
\end{tikzpicture}%
\endgroup
    \caption{Delay estimation bounds at~$E_b/N_0 = 50~\si{\dB}$ for a fixed sequence of~$N=16$ cyclic QPSK symbols.}
    \label{fig:bounds_vs_range}
\end{figure}
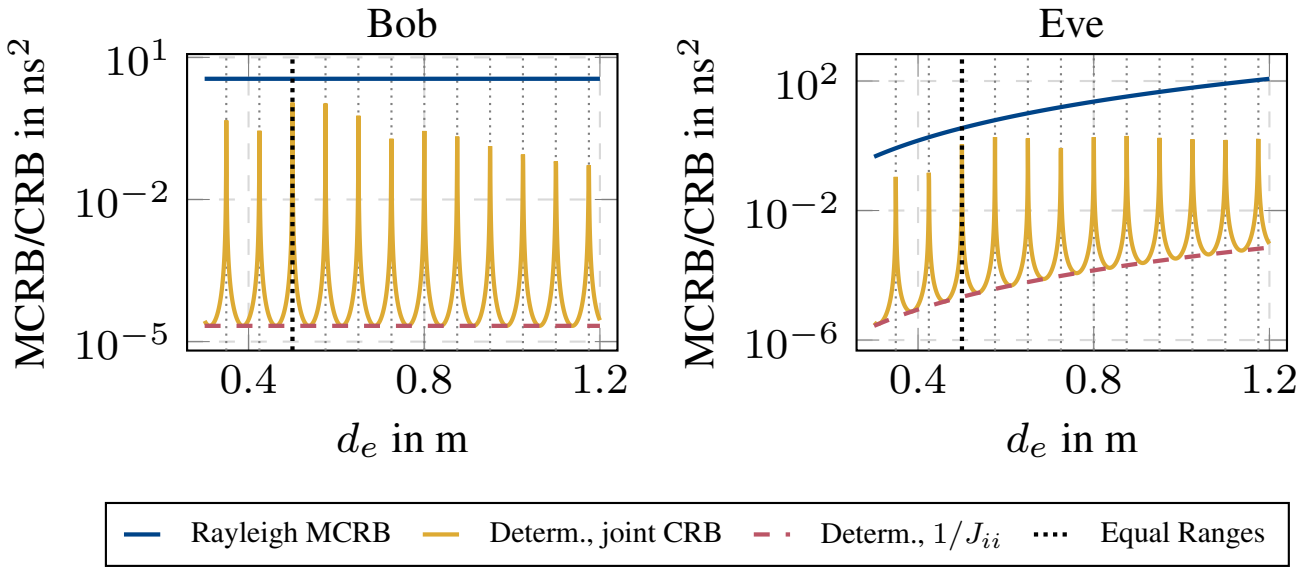
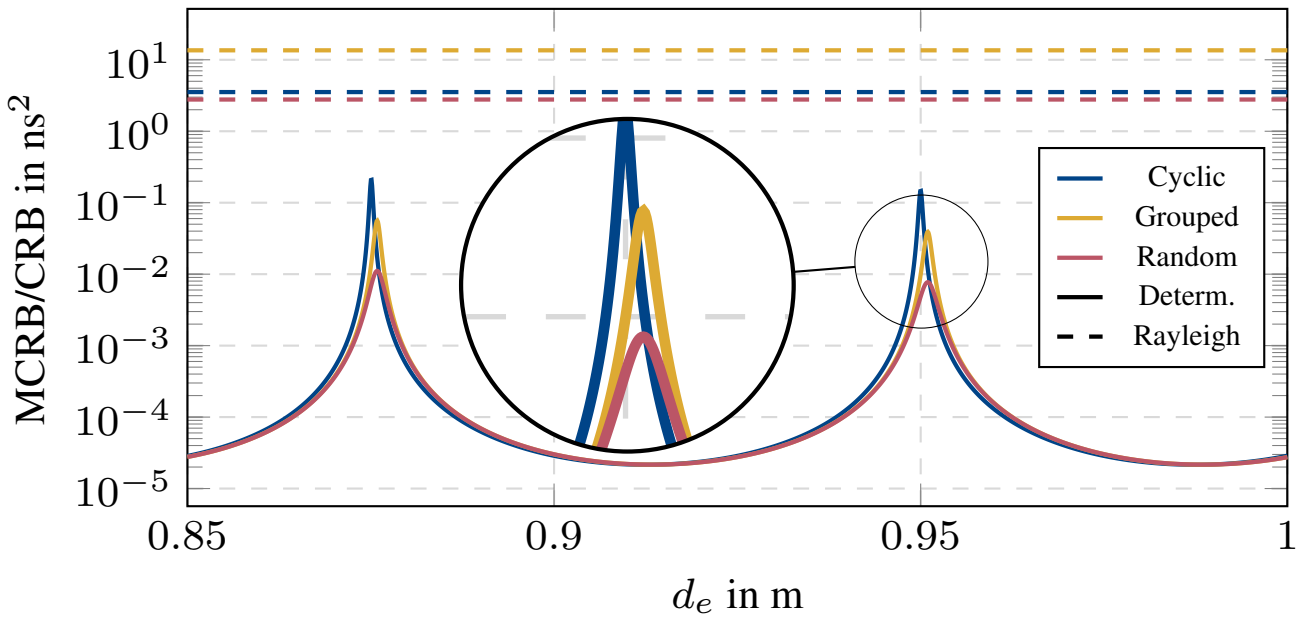
\begin{figure}
    \centering
\usetikzlibrary{spy}
\providecommand{\sensingPlotFontScale}{0.8}
\begingroup
\normalsize
\makeatletter
\pgfmathsetmacro{\sensingPlotFontSize}{\sensingPlotFontScale*\f@size}
\makeatother
\fontsize{\sensingPlotFontSize pt}{\sensingPlotFontScale\baselineskip}\selectfont
\begin{tikzpicture}[spy using outlines={circle, magnification=2.5,
    size=2.2cm, connect spies}]
    \begin{semilogyaxis}[
        width=\linewidth, height=0.55\linewidth,
        title style={yshift=-0.2cm},
        xlabel={$d_e$ in m}, ylabel={MCRB/CRB in ns$^2$},
        xmin=0.85, xmax=1.0, xtick={0.85,0.9,0.95,1.0},
        ytick={0.00001,0.0001,0.001,0.01,0.1,1,10}, yticklabels={$10^{-5}$,$10^{-4}$,$10^{-3}$,$10^{-2}$,$10^{-1}$,$10^{0}$,$10^{1}$},
        grid=major, grid style={dashed,gray!30},
        legend columns=1,
        legend image post style={xscale=0.5},
        legend style={at={(0.98,0.5)}, anchor=east,
            draw=black, nodes={scale=0.7}, /tikz/column sep=0.5em},
        unbounded coords=jump,
    ]
        \addplot[plot0, thick, no marks]
            table[x=eve_m,y=cyclic_crb_ns2,col sep=comma]
            {data/sensing_distance_qpsk/symbol_ordering_bob.csv};
        \addlegendentry{Cyclic}
        \addplot[plot1, thick, no marks]
            table[x=eve_m,y=grouped_crb_ns2,col sep=comma]
            {data/sensing_distance_qpsk/symbol_ordering_bob.csv};
        \addlegendentry{Grouped}
        \addplot[plot2, thick, no marks]
            table[x=eve_m,y=shuffled_crb_ns2,col sep=comma]
            {data/sensing_distance_qpsk/symbol_ordering_bob.csv};
        \addlegendentry{Random}
        \addplot[plot0, thick, dashed, no marks, forget plot]
            table[x=eve_m,y=cyclic_mcrb_ns2,col sep=comma]
            {data/sensing_distance_qpsk/symbol_ordering_bob.csv};
        \addplot[plot1, thick, dashed, no marks, forget plot]
            table[x=eve_m,y=grouped_mcrb_ns2,col sep=comma]
            {data/sensing_distance_qpsk/symbol_ordering_bob.csv};
        \addplot[plot2, thick, dashed, no marks, forget plot]
            table[x=eve_m,y=shuffled_mcrb_ns2,col sep=comma]
            {data/sensing_distance_qpsk/symbol_ordering_bob.csv};
        \addlegendimage{plot3, thick}
        \addlegendentry{Determ.}
        \addlegendimage{plot3, thick, dashed}
        \addlegendentry{Rayleigh}
        \coordinate (boundDetail) at (axis cs:0.9501,0.015);
        \coordinate (boundLens) at (axis cs:0.91,0.007);
    \end{semilogyaxis}
    \spy[black, semithick] on (boundDetail) in node [fill=white] at (boundLens);
\end{tikzpicture}%
\endgroup
    \caption{Delay estimation bounds for Bob at~$E_b/N_0 = 50~\si{\dB}$ for different orderings of the same~$N=16$ QPSK symbols.}
    \label{fig:bounds_vs_range_const_order}
    \vspace{-0.5cm}
\end{figure}

\section{Code Design}

The encoder network~$f_{\boldtheta}$ is first pre-trained for~$5000$ optimization steps with batch size~$256$ using the categorical cross-entropy loss \(\mathcal L_{\mathrm{CCE}}\) as a surrogate objective for communication reliability. Afterwards, it is fine-tuned for~$10000$ steps using a weighted loss function to additionally incorporate the sensing and leakage criteria
\begin{align}
    \mathcal{L} = w_c\frac{\mathcal{L}_{\mathrm{CCE}}}{\log{|\mathcal{M}|}} + w_s\left(\frac{\mathcal{L}_{s,{\tau_b}}}{2L^{\mathrm{ref}}_{s,{\tau_b}}} + \frac{\mathcal{L}_{s,{\tau_e}}}{2L^{\mathrm{ref}}_{s,{\tau_e}}} \right) + w_l\frac{I(M;\mathbf{Y}_{c,e})}{{\log{|\mathcal{M}|}}}\text{,}
\end{align}
where the weights are constrained such that they sum to one. The respective loss terms are normalized to account for their different numerical scales and make their weights easier to interpret. The normalization of the reliability and leakage loss terms depends only on the number of messages. The sensing loss terms are the delay bounds averaged over the current codebook, denoted by~$\mathcal{L}_{s,{\tau_i}}=\overline{\mathrm{MCRB}}_i(\boldtau)$,~$i\in\{b,e\}$ for Rayleigh block fading and~$\mathcal{L}_{s,{\tau_i}}=\overline{\mathrm{CRB}}_i(\boldtau)$ for deterministic propagation, respectively. They are normalized with respect to a reference loss~$L_{s,\tau_i}^{\mathrm{ref}}$ that is the corresponding averaged MCRB/CRB computed once from the pre-trained encoder codebook. At each training iteration, we uniformly sample from~$E_b/N_0\in\left[30,55\right]\si{\dB}$ to facilitate sufficient generalization to various noise levels. For the encoder's neural network, we employ an architecture similar to that in~\cite{kimShortLengthCodeDesigns2024}, composed of five fully connected hidden layers with exponential linear unit (ELU) activations. Moreover, each odd-numbered layer is multiplicatively conditioned with a learned embedding of the one-hot input vector. The encoder output is normalized such that the transmission block has total energy of~$N$. In order to keep the focus of the threefold optimization problem on the encoder side, the receiver implements a maximum-likelihood decoder that has exact knowledge of the channel model and the encoder codebooks.

\section{Numerical Evaluation}

\begin{figure*}
    \centering
    \begin{subfigure}{\linewidth}
        \centering
        \input{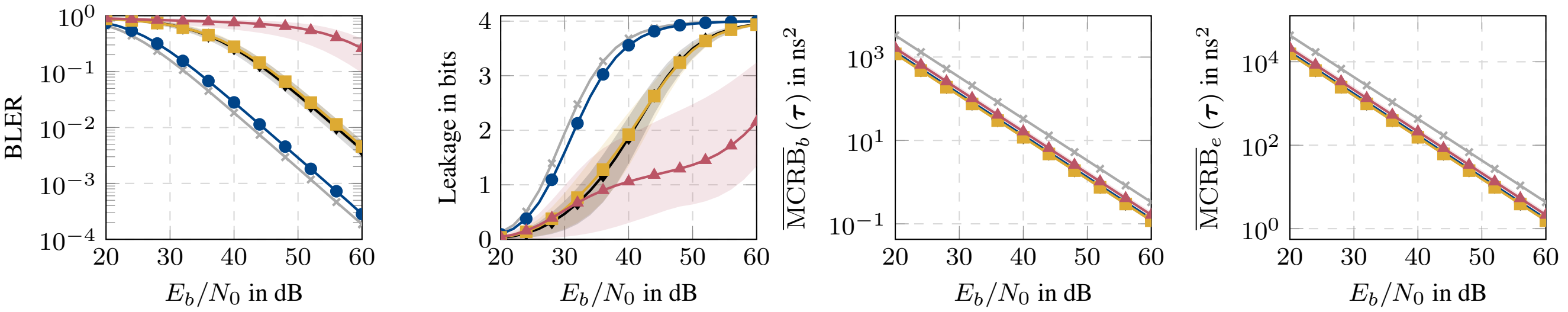}
        \caption{Rayleigh block fading.}
        \label{fig:three_objective_rayleigh}
    \end{subfigure}
    \par\medskip
    \begin{subfigure}{\linewidth}
        \centering
        \input{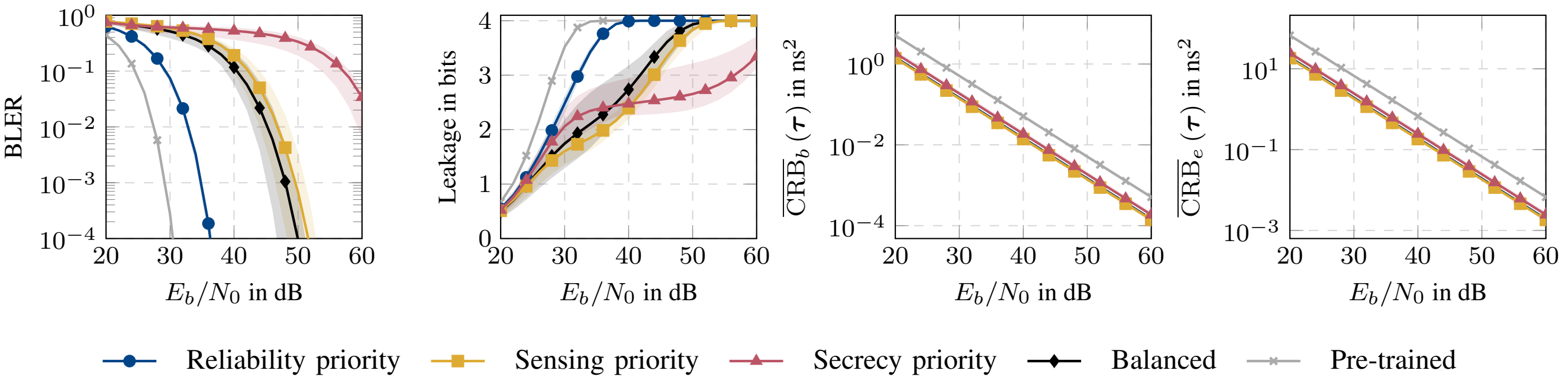}
        \caption{Deterministic block fading.}
        \label{fig:three_objective_deterministic}
    \end{subfigure}
    \caption{Reliability, leakage, and delay bounds of the learned secure ISAC system under different channel models.}
    \label{fig:three_objective}
\end{figure*}

\begin{figure*}
    \centering
    \def\iqDataPrefix{deterministic-seed-8}
\providecommand{\iqPlotScale}{0.8}
\begingroup
\small
\scalebox{\iqPlotScale}{%
\begin{tikzpicture}
\begin{groupplot}[
    group style={group size=5 by 1, horizontal sep=0.045\linewidth,
        y descriptions at=edge left},
    scale only axis,
    width=0.155\linewidth, height=0.155\linewidth,
    xmin=-4, xmax=4, ymin=-4, ymax=4,
    xtick={-4,-2,0,2,4}, ytick={-4,-2,0,2,4},
    xlabel={$I$}, ylabel={$Q$},
    grid=major, grid style={dashed,gray!30},
    tick align=inside,
    title style={yshift=-0.1cm},
    every axis plot/.append style={only marks, mark=*, mark size=0.7pt},
]
    \nextgroupplot[title={Pre-training}]
    \addplot[plot4] table[x=I,y=Q,col sep=comma]
        {data/representative_iq/\iqDataPrefix-pretrained-iq.csv};

    \nextgroupplot[title={Reliability Priority}]
    \addplot[plot0] table[x=I,y=Q,col sep=comma]
        {data/representative_iq/\iqDataPrefix-communication-priority-iq.csv};

    \nextgroupplot[title={Sensing Priority}]
    \addplot[plot1] table[x=I,y=Q,col sep=comma]
        {data/representative_iq/\iqDataPrefix-sensing-priority-iq.csv};

    \nextgroupplot[title={Secrecy Priority}]
    \addplot[plot2] table[x=I,y=Q,col sep=comma]
        {data/representative_iq/\iqDataPrefix-leakage-priority-iq.csv};

    \nextgroupplot[title={Balanced}]
    \addplot[plot3] table[x=I,y=Q,col sep=comma]
        {data/representative_iq/\iqDataPrefix-balanced-iq.csv};

\end{groupplot}
\end{tikzpicture}%
}%
\endgroup
    \caption{Encoder constellations under deterministic block fading for each weighting strategy and the pre-trained baseline, pooling all~$N|\mathcal{M}|$ symbols from the learned codebook for one representative initialization seed.}
    \label{fig:representative_iq}
    \vspace{-0.3cm}
\end{figure*}
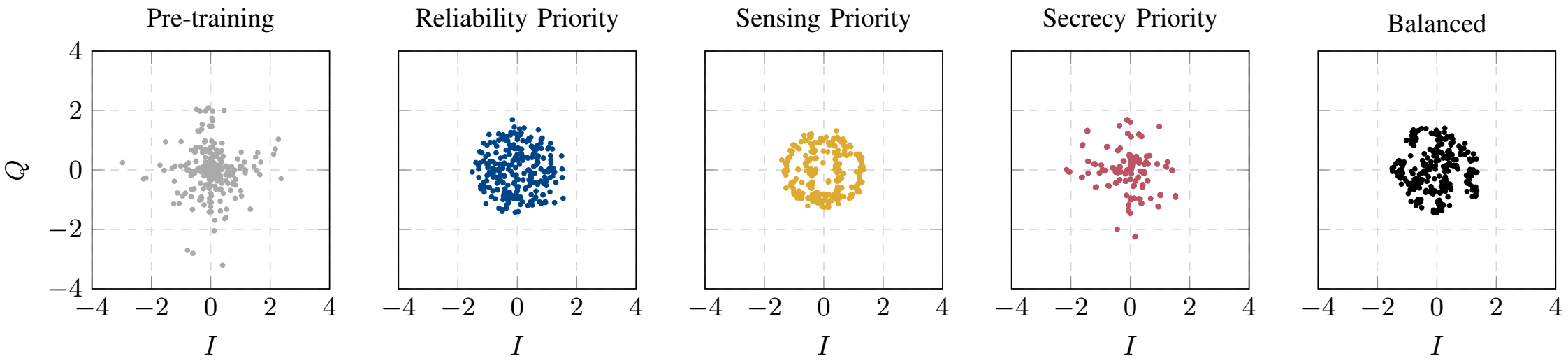

We next characterize the reliability-sensing-secrecy trade-off achieved by the learned code design in terms of its BLER, leakage and MCRB/CRB for delay estimation. We consider a code with~$K=4$ and~$N=16$. In addition to the pre-trained baseline, we consider the loss weighting configurations from Table~\ref{tab:trade-off}.

\begin{table}[h!]
\caption{Loss weighting configurations.}
\label{tab:trade-off}
\footnotesize
\centering
\begin{tabular}{l c c c}
\toprule
&$w_c$&$w_s$&$w_l$ \\
\midrule
Reliability priority &~$0.7$&~$0.15$&~$0.15$\\
Sensing priority &~$0.15$&~$0.7$&~$0.15$\\
Secrecy priority &~$0.15$&~$0.15$&~$0.7$\\
Balanced trade-off &~$1/3$&~$1/3$&~$1/3$\\
\bottomrule
\end{tabular}
\vspace{-0.2cm}
\end{table}

Fig.~\ref{fig:three_objective_rayleigh} and~\ref{fig:three_objective_deterministic} display the results of these experiments for the Rayleigh and deterministic block fading cases averaged over~$10$ initialization seeds. Focusing on the BLER, there is an increasing penalty relative to the pre-trained baseline, which was solely optimized with respect to the reliability objective. The largest degradation is observed when prioritizing secrecy, while the sensing-centered and balanced optimization scenarios range in between. In the leakage evaluation, the opposite trend is observed. The pre-trained models exhibit the highest leakage, while the leakage-optimized encoder can significantly decrease it. In the evaluated configurations, prioritizing secrecy reduces information leakage at the cost of higher BLER, illustrating the reliability–secrecy trade-off.

Moreover, the incorporation of the leakage metric shows a high variance in the obtained results, i.e., across initializations the neural encoder finds various, differently impactful solutions to the problem of leakage minimization. This seed-dependent variance increases with the weight assigned to the leakage criterion.

With respect to the sensing performance in terms of the averaged MCRB/CRB, the simulations show that a modest weight of the bounds within the loss function already reduces the bound by approximately~$5-6~\si{\dB}$ relative to the pre-trained baseline. The secrecy-priority configuration shows some slight deterioration relative to the other fine-tuned designs. In the evaluated Rayleigh-fading scenario, all fine-tuned configurations reduce the average MCRB relative to the pre-trained baseline. However, under deterministic propagation, as observed in Fig.~\ref{fig:bounds_vs_range_const_order} for a constant modulus constellation, the potential for decreasing the bound by optimizing symbol ordering is significantly higher in target ranges where the FIM approaches a regime of strong parameter coupling.

Fig.~\ref{fig:representative_iq} illustrates the learned encoder constellations for a representative example under the deterministic block fading channel. Under the optimization with reliability priority, the pre-trained baseline constellation transitions into a more compact structure since the sensing metric favors equal-modulus symbols and the leakage metric lower codeword distinguishability. When prioritizing the sensing criterion, this compact constellation begins to produce a ring shape as the symbols are drawn to the unit circle. On the other hand, the leakage-priority configuration places more symbols near the origin. This change accompanies the lower information leakage observed in Fig.~\ref{fig:three_objective}. Lastly, the balanced encoder generates a hybrid constellation where all of the aforementioned aspects can be observed.

\section{Conclusion}
We proposed a learning-based framework for designing wiretap channel codes that incorporates a sensing criterion, namely the MCRB/CRB for two-target delay estimation, into the optimization procedure. The analysis of the estimation bounds identified their strong dependence on the sensing geometry and the composition of the transmitted block. Finally, we illustrated the trade-off achieved by these codes in terms of the BLER, leakage and the delay estimation bound for the respective target under different loss-weight configurations. In the evaluated configurations, prioritizing secrecy reduced information leakage at the cost of higher BLER, while modest sensing weights reduced the average delay-estimation bounds relative to reliability-only pre-training. These results demonstrate the potential of joint code design for balancing communication, secrecy, and sensing objectives under the considered channel models.

\appendix[Marginalized Likelihood in Rayleigh Fading]
For brevity, write~$ \mathbf{y} = \mathbf{y}_{c,e}$,~$H = H_{c,e}$ and~$\beta =\beta_{c,e}$. Moreover, we assume Rayleigh block fading such that~$H\sim\mathcal{CN}(0,\beta)$. The corresponding likelihood function can be obtained by marginalization with respect to the fading random variable as
\begin{multline}
    p(\mathbf{y}| m) = \int_{\mathbb{C}} p(\mathbf{y}| m, h) p_{H}(h) dh \\
    = \frac{1}{(\pi N_0)^N \pi\beta} \int_{\mathbb{C}} \exp\left( - \frac{\lVert \mathbf{y} -h\mathbf{v}_m \rVert^2}{N_0} - \frac{\left| h \right|^2}{\beta} \right) dh \text{.}
\end{multline}
Expanding the exponent and completing the square gives
\begin{align}
    & - \frac{\lVert \mathbf{y}\rVert^2}{N_0} - s\left|h\right|^2 + h^*t + ht^*\\
    = &  - \frac{\lVert \mathbf{y}\rVert^2}{N_0} - s\left| h - \frac{t}{s} \right|^2 + \frac{\left| t \right|^2}{s} \text{,} \\
    & \text{where} \quad  s = \frac{\lVert \mathbf{v}_m\rVert^2}{N_0} +\frac{1}{\beta}\text{,} \quad t = \frac{\mathbf{v}_m^{\mathrm{H}}\mathbf{y}}{N_0} \text{.}
\end{align}
Using the complex Gaussian integral, we obtain
\begin{multline}
    p(\mathbf{y}| m) = \frac{1}{(\pi N_0)^N \pi\beta} \exp\left(  - \frac{\lVert \mathbf{y}\rVert^2}{N_0} + \frac{\left| t \right|^2}{s}\right) \\
    \times \int_{\mathbb{C}} \exp\left( -s\left| h - \frac{t}{s} \right|^2 \right) dh \\
    = \frac{1}{(\pi N_0)^N\beta s} \exp\left(  - \frac{\lVert \mathbf{y}\rVert^2}{N_0} + \frac{\left| t \right|^2}{s}\right) \\
    = \frac{1}{\pi^N N_0^N\left( \frac{\beta\lVert \mathbf{v}_m\rVert^2}{N_0} + 1 \right)} \\
    \times \exp\left( - \frac{\lVert \mathbf{y}\rVert^2}{N_0} + \frac{\beta \left|\mathbf{v}_m^\mathrm{H}\mathbf{y} \right|^2}{N_0\left(N_0 + \beta \lVert \mathbf{v}_m \rVert^2 \right)} \right) \text{.}
\end{multline}
The marginalization of this complex Gaussian distribution again yields a complex Gaussian, defined as
\begin{align}
    p(\mathbf{y}| m) \overset{!}{=} \frac{1}{\pi^N\det\boldsigma_m} \exp\left( -\mathbf{y}^H \boldsigma_m^{-1} \mathbf{y} \right) \text{,}
\end{align}
where we can determine the covariance matrix~$\boldsigma_m$ via
\begin{align}
    \mathbf{y}^H \boldsigma_m^{-1} \mathbf{y} & \overset{!}{=} \mathbf{y}^\mathrm{H}\left(\frac{1}{N_0}\mathbf{I}_N - \frac{\beta}{N_0\left(N_0 + \beta \lVert \mathbf{v}_m \rVert^2\right)} \mathbf{v}_m\mathbf{v}_m^\mathrm{H} \right)\mathbf{y} \\
    & = \mathbf{y}^\mathrm{H} \left(\mathbf{A} - \mathbf{B} \right) \mathbf{y} \text{,}
\end{align}
\begin{align}
    \mathbf{I}_N & \overset{!}{=} \boldsigma_m^{-1}\boldsigma_m  = \left(\mathbf{A} - \mathbf{B} \right) \left(a\mathbf{I}_N + b\mathbf{v}_m \mathbf{v}_m^\mathrm{H} \right) \\
    & = \frac{a}{N_0} \mathbf{I}_N + \mathbf{v}_m \mathbf{v}_m^\mathrm{H} \\
    & \times \left(\frac{b}{N_0} - \frac{\beta}{N_0\left(N_0 + \beta \lVert \mathbf{v}_m \rVert^2 \right)}  \left( a + b \lVert \mathbf{v}_m \rVert^2 \right) \right) \text{.}
\end{align}
Choosing~$a=N_0$ and~$b=\beta$ satisfies this identity, yielding
\begin{align}
    \boldsigma_m = N_0 \mathbf{I}_N + \beta \mathbf{v}_m\mathbf{v}_m^\mathrm{H} \text{.}
\end{align}
Finally, the calculation of the determinant follows from the matrix determinant lemma~\cite{seber2008matrix}.

\bibliographystyle{IEEEtran}
\bibliography{IEEEabrv,refs}

@STRING{IEEE_J_JSAC       = "{IEEE} J. Sel. Areas Commun."}

@STRING{IEEE_J_COM        = "{IEEE} Trans. Commun."}

@STRING{IEEE_J_WCOM       = "{IEEE} Trans. Wireless Commun."}

@STRING{IEEE_J_IT         = "{IEEE} Trans. Inf. Theory"}

@STRING{IEEE_J_SAIT       = "{IEEE} J. Sel. Areas Inf. Theory"}

@IEEEtranBSTCTL{IEEEexample:BSTcontrol,
  CTLdash_repeated_names = "no"
}

@inproceedings{kimShortLengthCodeDesigns2024,
  title = {Short-{{Length Code Designs}} for {{Integrated Sensing}} and {{Communications Using Deep Learning}}},
  booktitle = {{{ICC}} 2024 - {{IEEE International Conference}} on {{Communications}}},
  author = {Kim, Muah and others},
  year = 2024,
  month = jun,
  pages = {3536--3541},
}

@misc{kimShortLengthCodeDesigns2026,
  title = {Short-{{Length Code Designs}} for {{Integrated Sensing}} and {{Communications}}: {{A Deep Learning Approach}}},
  shorttitle = {Short-{{Length Code Designs}} for {{Integrated Sensing}} and {{Communications}}},
  author = {Kim, Muah and others},
  year = 2026,
  month = sep,
  number = {arXiv:2609.33605},
  eprint = {2609.33605},
  primaryclass = {cs.LG},
  publisher = {arXiv},
  doi = {10.48550/arXiv.2609.33605},
  urldate = {2026-09-29},
  url = {http://arxiv.org/abs/2609.33605}
}

@book{kayFundamentalsStasticalSignalProcessingEstimationTheory1993,
author = { Kay, Steven M. },
title = { Fundamentals of Statistical Signal Processing: Estimation Theory },
publisher = {Prentice Hall PTR},
year = {1993},
address = { Upper Saddle River, NJ },
}

@article{liuSensingCommunicationSignals2025a,
  title = {Sensing {{With Communication Signals}}: {{From Information Theory}} to {{Signal Processing}}},
  shorttitle = {Sensing {{With Communication Signals}}},
  author = {Liu, Fan and others},
  year = 2025,
  journal = IEEE_J_JSAC,
  pages = {1--30},
}

@book{proakis2013,
  author    = {Proakis, John G. and Salehi, Masoud},
  title     = {Digital Communications},
  edition   = {5th},
  publisher = {McGraw-Hill},
  year      = {2008},
  address   = {New York},
  isbn      = {978-0-07-295716-7}
}

@book{skolnik2008,
  author   = {Skolnik, Merrill I.},
  title    = {{Radar Handbook}},
  pages    = {1328},
  edition  = 3,
  publisher = {McGraw-Hill Education},
  year     = {2008},
  doi      = {},
}

@article{millerModifiedCramerRaoBound1978,
  title = {A Modified {{Cram\'er-Rao}} Bound and Its Applications ({{Corresp}}.)},
  author = {Miller, R. and Chang, Chow},
  year = 1978,
  month = may,
  journal = IEEE_J_IT,
  volume = {24},
  number = {3},
  pages = {398--400},
}

@article{giniModifiedCramerRaoBound1998,
  title = {The Modified {{Cramer-Rao}} Bound in Vector Parameter Estimation},
  author = {Gini, F. and Reggiannini, R. and Mengali, U.},
  year = 1998,
  month = jan,
  journal = IEEE_J_COM,
  volume = {46},
  number = {1},
  pages = {52--60},
}

@book{seber2008matrix,
  author    = {Seber, George A. F.},
  title     = {A Matrix Handbook for Statisticians},
  publisher = {John Wiley \& Sons},
  address   = {Hoboken, NJ},
  year      = {2008}
}

@inproceedings{seifertModularNeuralWiretap2025,
  title = {Modular {{Neural Wiretap Codes}} for {{Fading Channels}}},
  booktitle = {2025 {{IEEE}} 36th {{International Symposium}} on {{Personal}}, {{Indoor}} and {{Mobile Radio Communications}} ({{PIMRC}})},
  author = {Seifert, Daniel and G{\"u}nl{\"u}, Onur and Schaefer, Rafael F.},
  year = 2025,
  month = sep,
  pages = {1--5},
}

@article{wellingSecureIntegratedSensing2026a,
  title = {Secure {{Integrated Sensing}} and {{Communication}}: {{Information Theory Offers Insights}}},
  shorttitle = {Secure {{Integrated Sensing}} and {{Communication}}},
  author = {Welling, Truman and G{\"u}nl{\"u}, Onur and Yener, Aylin},
  year = 2026,
  journal = {IEEE BITS the Information Theory Magazine},
  pages = {1--12},
}

@article{matsuminePhysicalLayerSecurity2025a,
  title = {Physical {{Layer Security}} for {{Integrated Sensing}} and {{Communication}}: {{A Survey}}},
  shorttitle = {Physical {{Layer Security}} for {{Integrated Sensing}} and {{Communication}}},
  author = {Matsumine, Toshiki and Ochiai, Hideki and Shikata, Junji},
  year = 2025,
  journal = {IEEE Open Journal of the Communications Society},
  volume = {6},
  pages = {6690--6743},
}

@inproceedings{liuDeterministicRandomTradeoffIntegrated2023,
  title = {Deterministic-{{Random Tradeoff}} of {{Integrated Sensing}} and {{Communications}} in {{Gaussian Channels}}: {{A Rate-Distortion Perspective}}},
  shorttitle = {Deterministic-{{Random Tradeoff}} of {{Integrated Sensing}} and {{Communications}} in {{Gaussian Channels}}},
  booktitle = {2023 {{IEEE International Symposium}} on {{Information Theory}} ({{ISIT}})},
  author = {Liu, Fan and others},
  year = 2023,
  month = jun,
  pages = {2326--2331},
}

@article{ranaShortBlocklengthWiretap2023,
  title = {Short {{Blocklength Wiretap Channel Codes}} via {{Deep Learning}}: {{Design}} and {{Performance Evaluation}}},
  shorttitle = {Short {{Blocklength Wiretap Channel Codes}} via {{Deep Learning}}},
  author = {Rana, Vidhi and Chou, R{\'e}mi A.},
  year = 2023,
  month = mar,
  journal = IEEE_J_COM,
  volume = {71},
  number = {3},
  pages = {1462--1474},
}

@article{gunluSecureIntegratedSensing2023,
  title = {Secure {{Integrated Sensing}} and {{Communication}}},
  author = {G{\"u}nl{\"u}, Onur and others},
  year = 2023,
  journal = IEEE_J_SAIT,
  volume = {4},
  pages = {40--53},
}

@inproceedings{wellingLowlatencySecureIntegrated2024,
  title = {Low-Latency {{Secure Integrated Sensing}} and {{Communication}} with {{Transmitter Actions}}},
  booktitle = {2024 {{IEEE}} 25th {{International Workshop}} on {{Signal Processing Advances}} in {{Wireless Communications}} ({{SPAWC}})},
  author = {Welling, Truman and G{\"u}nl{\"u}, Onur and Yener, Aylin},
  year = 2024,
  month = sep,
  pages = {351--355},
}

@article{suSensingAssistedEavesdropperEstimation2024,
  title = {Sensing-{{Assisted Eavesdropper Estimation}}: {{An ISAC Breakthrough}} in {{Physical Layer Security}}},
  shorttitle = {Sensing-{{Assisted Eavesdropper Estimation}}},
  author = {Su, Nanchi and Liu, Fan and Masouros, Christos},
  year = 2024,
  month = apr,
  journal = IEEE_J_WCOM,
  volume = {23},
  number = {4},
  pages = {3162--3174},
}

\end{document}